\documentclass[aps,prd,twocolumn,10pt,nofootinbib]{revtex4-2}
\usepackage{amsmath}
\usepackage[normalem]{ulem}
\usepackage{booktabs}
\usepackage{graphicx}
\usepackage{multirow}
\usepackage[colorlinks=true, linkcolor=blue, citecolor=blue, urlcolor=blue]{hyperref}
\begin{document}
\title{Determination of \texorpdfstring{$\alpha_s(M_Z)$}{alpha\_s(M\_Z)} from QCD sum rules for the moments of charm-quark pseudoscalar current correlators}
\author{Qing Yu}
\email{yuq@swust.edu.cn}
\author{Hua Zhou}
\email{zhouhua@swust.edu.cn}
\affiliation{School of Mathematics and Physics, Southwest University of Science and Technology, Mianyang 621010, China}
\author{Xing-Gang Wu}
\email{wuxg@cqu.edu.cn}
\affiliation{Department of Physics, Chongqing Key Laboratory for Strongly Coupled Physics, Chongqing University, Chongqing 401331, China}
\date{\today}
\begin{abstract}
We determine the strong coupling constant $\alpha_s(M_Z)$ at the $Z$-boson mass scale from the moments of the charm-quark pseudoscalar current correlators. For this purpose, we use the zeroth moment $M^{P}_{0}$ and the dimensionless ratio $\mathcal{R}^{P}_{1}$, whose perturbative parts depend on the charm-quark mass only logarithmically. We apply the characteristic-operator approach of the principle of maximum conformality (PMC), in which the $\{\beta_i\}$- and $\{\gamma_i\}$-dependent terms are used to fix the effective running coupling and the running quark mass simultaneously, in accordance with their respective renormalization group equations. The resulting perturbative series is conformal and free of any residual scale dependence. Matching the lattice-QCD results for $M^{P,\mathrm{lat}}_{0}$ and $\mathcal{R}^{P,\mathrm{lat}}_{1}$ to the PMC predictions, we obtain $\alpha_s(M_Z)\big|^{M^{P}_{0}}_{\mathrm{PMC}}=0.1159\pm0.0002^{+0.0059}_{-0.0024}$ and $\alpha_s(M_Z)\big|^{\mathcal{R}^{P}_{1}}_{\mathrm{PMC}} = 0.1165\pm0.0003^{+0.0037}_{-0.0045}$. The first error collects the lattice, condensate, and charm-quark mass uncertainties, and the second estimates the uncertainty due to the uncalculated higher-order terms; the latter dominates and reflects the proximity of the PMC scale to the charm-mass threshold. Both results agree with the PDG average to within $1\sigma$.
\end{abstract}
\maketitle
The strong coupling constant $\alpha_s$ is not a physical observable but a fundamental parameter of the Standard Model: it sets the strength of the strong interaction between quarks and gluons, and its scale dependence is of central phenomenological interest~\cite{Yu:2021yvw, Deur:2023dzc}. Owing to color confinement, neither quarks nor gluons can be observed as free particles, so that $\alpha_s$ must instead be extracted from physical observables. Determinations exist for a broad range of processes, and among them the charmonium system provides an independent and complementary handle: the correlation function of the charm-quark current can be calculated in perturbation theory at short distances, while at long distances it is determined by the charmonium spectrum, so that a single correlator probes both regimes~\cite{Shifman:1978bx, Shifman:1978by}. The moments of these correlators are among the quantities for which the operator product expansion (OPE), which separates perturbative from nonperturbative physics, is best under control, and they are therefore well suited to a determination of $\alpha_s$ in the charm region.

The moments $M^{P}_{n}$ are the Taylor coefficients at $q^2=0$ of $\Pi^{P}(q^{2})$, the correlator of the charm-quark pseudoscalar current~\cite{Shifman:1978bx,Shifman:1978by}; since $\Pi^{P}(q^{2})$ is analytic for $q^{2}<4m_{c}^{2}$, this expansion is well defined within the radius of convergence set by the lowest threshold. Within the OPE, the moment can be decomposed as the sum of a perturbative and a nonperturbative part, $M^{P}_{n}=M^{P,\mathrm{pert}}_{n}+M^{P,\mathrm{n.p.}}_{n}$, with the latter given by vacuum condensates of increasing dimension. The perturbative part has the form
\begin{equation}
M_{n}^{P,\mathrm{pert}}
=(2\overline{m}_c)^{-2n}\sum_{i=0}^{\infty}\mathcal{C}^P_{n,i} a_s^{i}(\mu_r),
\label{eq1}
\end{equation}
where $\mu_r$ is the renormalization scale, $\overline{m}_c=\overline{m}_c(\mu_r)$ is the charm-quark running mass in the $\overline{\mathrm{MS}}$ scheme, and $a_s(\mu_r)=\alpha_s(\mu_r)/\pi$; the coefficients $\mathcal{C}^P_{n,i}$ are known through $\mathcal{O}(\alpha_s^3)$~\cite{Maier:2009fz,Maier:2017ypu}. 

In practice, the OPE is reliable only for the low moments. As $n$ grows, the weight $s^{-(n+1)}$ in the dispersion integral concentrates the moment near the charm threshold, where the partonic description is weakest and the individual charmonium resonances dominate. We therefore use only $M^{P}_{n}$ with $n=0,1,2$, whose nonperturbative corrections stay at the per-mille level and for which reliable lattice results are available.
As Eq.~(\ref{eq1}) shows, every moment carries the overall factor $1/\overline{m}_c^{2n}$. For the zeroth moment, $M^{P}_{0}$, this factor is absent, and the $\overline{m}_c$ dependence enters only through $\ln[\mu_r^{2}/\overline{m}_c^{2}]$, first at $\mathcal{O}(\alpha_s^{2})$. For $n\geq1$, neighboring moments carry different powers of $\overline{m}_c$, so that the mass factor does not cancel when they are compared directly; a ratio construction is therefore used~\cite{Maezawa:2016vgv,Petreczky:2019ozv}:
\begin{equation}
\mathcal{R}_{n}^{P} = \frac{\left(M_{n}^{P}\right)^{1/n}}{\left(M_{n+1}^{P}\right)^{1/(n+1)}}.
\label{Rnq}
\end{equation}
The mass factor therefore cancels in $\mathcal{R}_{n}^{P}$ at leading order, and the $\overline{m}_c$ dependence is again logarithmic in the perturbative part, entering only through the running of $\alpha_s$. The ratio also retains sensitivity to $\alpha_s$ while being nearly independent of $\overline{m}_c$: since neighboring moments enter the numerator and the denominator, their common mass dependence and part of the individual moment uncertainties cancel in the combination. Thus, in the following, we adopt $M^{P}_{0}$ and $\mathcal{R}_{1}^{P}$ to determine $\alpha_s$.

As for the perturbative part of these moments, the initial fixed-order pQCD series retains a dependence on the arbitrary renormalization scale $\mu_r$, which is conventionally regarded as an important source of theoretical uncertainty\footnote{A physical observable cannot depend on the choice of $\mu_r$; this scale dependence originates from the mismatch between the perturbative coefficients and the running of scale-dependent parameters such as the strong coupling constant.}. In existing analyses of these moments, $\mu_r$ is set to $\overline{m}_c$ and varied over the range $1$--$4~\mathrm{GeV}$ to estimate the scale uncertainty. The scale dependence is mild in high-energy processes, where $\alpha_s$ is small; for these moments, however, it is amplified by two effects. First, the inverse powers $\overline{m}_c^{-2n}$ inherit the $\mu_r$ dependence of the running mass.\footnote{Even for the low-order moments and the ratios, the $\mu_r$ dependence of the running mass is logarithmic, but it can still introduce sizable scale uncertainties.} Second, $\alpha_s(\overline{m}_c)\simeq0.4$ is not small, and the situation worsens at higher orders because of divergent renormalon contributions~\cite{Lautrup:1977hs, Beneke:1998ui}. 

To remove this scale dependence and improve the precision of the pQCD prediction, we apply the principle of maximum conformality (PMC)~\cite{Brodsky:2011ta, Mojaza:2012mf, Brodsky:2012rj, Brodsky:2013vpa}. A recent mini-review of the PMC is given in Ref.~\cite{Yan:2023hra}. The PMC extends the well-known Brodsky-Lepage-Mackenzie (BLM) method~\cite{Brodsky:1982gc} from one-loop order to all orders. It has been demonstrated that the PMC removes the conventional scheme and scale ambiguities simultaneously, in agreement with both the self-consistency requirements of the renormalization group~\cite{Brodsky:2012ms} and renormalization-group invariance~\cite{Wu:2018cmb}.

The renormalization group equations (RGEs) govern the scale evolution of the strong coupling constant and of the running quark mass through the QCD $\beta$ function and the quark mass anomalous dimension $\gamma_m$, respectively,
\begin{align}
\beta(a_s)&\equiv\frac{\mathrm{d}a_s}{\mathrm{d}\ln\mu_r^{2}}=-\sum_{i\geq0}\beta_i a_s^{i+2},\label{RGE1}\\
\gamma_m(a_s)\overline{m}_{q}&\equiv \frac{\mathrm{d}\overline{m}_{q}}{\mathrm{d}\ln\mu_r^{2}}
= -\overline{m}_{q}\sum_{i\geq0}\gamma_i a_s^{i+1}.
\label{RGE2}
\end{align}
In the $\overline{\mathrm{MS}}$ scheme, the expansion coefficients $\{\beta_i\}$ and $\{\gamma_i\}$ are known through five loops ($i\leq4$)~\cite{Chetyrkin:1997dh, Vermaseren:1997fq, Czakon:2004bu, Chetyrkin:2004mf, Baikov:2014qja, Baikov:2016tgj, Herzog:2017ohr}. These equations allow the nonconformal $\{\beta_i\}$- and $\{\gamma_i\}$-dependent terms of a fixed-order series to be resummed into the running of $\alpha_s$ and $\overline{m}_q$. On this basis we employ the PMC method, implemented with the characteristic-operator approach~\cite{Yan:2024oyb}. The method absorbs all the nonconformal $\{\beta_i\}$- and $\{\gamma_i\}$-dependent terms into the running of $\alpha_s$ and $\overline{m}_q$ simultaneously, thereby fixing the effective coupling constant $\alpha_s(Q_*)$ and the effective quark mass $\overline{m}_q(Q_*)$ at a single PMC scale $Q_*$. The resulting fixed-order series is conformal and free of any residual dependence on the renormalization scale. It can also improve the convergence of the pQCD series, since the renormalon-induced factorial growth is removed. Previous applications of the PMC approach have demonstrated its effectiveness in achieving scale-independent predictions and precise determinations of the heavy-quark masses $\overline{m}_{c,b}(\overline{m}_{c,b})$~\cite{Yan:2024oyb,Yu:2026sso}. Motivated by these applications, we extend this framework to the determination of the strong coupling constant.

To apply the PMC to the perturbative parts of the zeroth moment $M^{P,\mathrm{pert}}_{0}$ and of the ratios $\mathcal{R}^{P,\mathrm{pert}}_{n}$, we introduce a generic perturbative series $\rho$ and expand it in powers of $a_s$ through $\mathcal{O}(a_s^3)$ at the scale $\mu_r$:
\begin{equation}
\rho =r_0+\sum_{i=1}^3 r_i a_s^{i}(\mu_r),
\label{rhocon}
\end{equation}
where the coefficients $r_{i}$ are taken from Refs.~\cite{Maier:2009fz,Maier:2017ypu} and decompose into conformal parts $r_{i,0}$ and nonconformal terms associated with the $\{\beta_i\}$- and $\{\gamma_i\}$-dependent coefficients. Writing $\kappa\equiv\ln[\mu_r^{2}/\overline{m}_c^{2}]$, one has
\begin{align}
r_1 &= r_{1,0}, \label{r1}\\
r_2 &= r_{2,0}+\beta_0\hat{r}_{2,1}+\beta_0 r_{1,0}\kappa, \label{r2}\\
r_3 &= r_{3,0}+\beta_1 \hat{r}_{2,1}+2\beta_0 \hat{r}_{3,1}+\beta_0^{2} \hat{r}_{3,2} \label{r3}\\
&\quad+\left[\beta_1r_{1,0}-2\beta_0\gamma_0r_{1,0}+2\beta_0r_{2,0}+2\beta_0^{2}\hat{r}_{2,1}\right]\kappa \nonumber\\
&\quad+\beta_0^{2}r_{1,0}\kappa^2,
\end{align}
with $\mu_r$-independent coefficients $\hat{r}_{i,j\neq0}$. The one-loop mass anomalous dimension and the first two $\beta$-function coefficients are $\gamma_0=1$, $\beta_0=(11-2n_f/3)/4$, and $\beta_1=(102-38n_f/3)/16$, with $n_f$ being the number of active quark flavors.

The single effective scale $Q_*$ is fixed by requiring that all nonconformal $\{\beta_i\}$- and $\{\gamma_i\}$-dependent terms cancel; at the present accuracy this condition reads
\begin{equation}
\begin{aligned}
&\beta_0\left[\hat{r}_{2,1}+r_{1,0}L\right]a_s^{2}(Q_*)
+2\beta_0\bigg[\hat{r}_{3,1}+\frac{\beta_0}{2}\hat{r}_{3,2}\\
&\qquad+\frac{\beta_1}{2\beta_0}\hat{r}_{2,1}
+\Big(r_{2,0}+\beta_0\hat{r}_{2,1}-\gamma_0r_{1,0}
+\frac{\beta_1}{2\beta_0}r_{1,0}\Big)L\\
&\qquad+\frac{\beta_0}{2}r_{1,0}L^2\bigg]a_s^{3}(Q_*)=0,
\end{aligned}
\label{Qstar}
\end{equation}
where $L=\ln[Q_*^{2}/\overline{m}_c^{2}(Q_*)]$. The solution of Eq.~(\ref{Qstar}) is unique in the range of scales relevant here and is obtained numerically by iteration; as shown below, it lies between $1.1$ and $1.5~\mathrm{GeV}$, i.e., of order $\overline{m}_c$; at these scales the logarithms that the PMC resums, $L$, are sizable. With the nonconformal terms absorbed at this scale, the series of Eq.~(\ref{rhocon}) reduces to the conformal one below, which carries no scale dependence at the present fixed order:
\begin{equation}
\rho|_{\mathrm{PMC}}=r_0+r_{1,0} a_s(Q_*)+r_{2,0} a_s^{2}(Q_*)+r_{3,0} a_s^{3}(Q_*).
\label{ag1pmc}
\end{equation}

In addition to the perturbative series, the nonperturbative corrections $M^{P,\mathrm{n.p.}}_{n}$ are dominated by the leading gluon condensate,
\begin{equation}
M^{P,\mathrm{n.p.}}_{n}=\frac{\langle\mathcal{G}_2\rangle}{(2M_c)^{2n+4}} \left[a^{P,0}_{n}+a^{P,1}_{n}a_s(\mu_r)\right],
\label{npM0}
\end{equation}
where the gluon condensate $\langle\mathcal{G}_2\rangle=\langle(\alpha_s/\pi)G^a_{\mu\nu}G^{a\mu\nu}\rangle$ is scale invariant. We adopt the conservative interval $\langle\mathcal{G}_2\rangle=0.005\pm0.004~\mathrm{GeV}^4$~\cite{Ioffe:2005ym}; this input enters the uncertainty denoted $\Delta\mathrm{n.p.}$ below. The leading-order coefficients $a^{P,0}_{n}$ and the NLO coefficients $a^{P,1}_{n}$ are given in Refs.~\cite{Narison:1983kn, Broadhurst:1994qj}. For the zeroth moment $M^{P,\mathrm{n.p.}}_{0}$, they are $a^{P,0}_{0}=14.0368$ and $a^{P,1}_{0}=74.1453$, while the coefficients for the remaining cases are collected in Ref.~\cite{Yu:2026sso}.

Inserting the moments $M^{P}_{n}$, which combine the perturbative series with the condensate contribution of Eq.~(\ref{npM0}), into the definition of the ratio in Eq.~(\ref{Rnq}), we obtain a nonperturbative correction of the form
\begin{equation}
\mathcal{R}_{n}^{P,\mathrm{n.p.}}=\frac{\langle\mathcal{G}_2\rangle\,\overline{m}_c^{2n}(\mu_r)}{(2M_c)^{2n+4}} \left[b^{P,0}_{n}+b^{P,1}_{n}a_s(\mu_r)\right],
\label{npR1}
\end{equation}
where the dimensionless coefficients $b^{P,i}_{n}$ collect the contributions of the two moments $M^{P}_{n}$ and $M^P_{n+1}$ entering $\mathcal{R}^{P}_{n}$. Since $\langle\mathcal{G}_2\rangle$ is renormalization-group invariant, the scale enters Eq.~(\ref{npR1}) only through the explicit dependence on $a_s(\mu_r)$ and $\overline{m}_c(\mu_r)$. For the ratio $\mathcal{R}^{P}_{1}$, these coefficients read
\begin{align}
b^{P,0}_{1}&=\frac{4}{\sqrt{\mathcal{C}^P_{2,0}}}
\left[
a^{P,0}_{1}
-\frac{1}{2}\left(\frac{\overline{m}_c}{M_c}\right)^{2}
\frac{a^{P,0}_{2}\,\mathcal{C}^P_{1,0}}{\mathcal{C}^P_{2,0}}
\right],\\
b^{P,1}_{1}&=\frac{4}{\sqrt{\mathcal{C}^P_{2,0}}}
\left\{
a^{P,1}_{1}
-\frac{a^{P,0}_{1}\,\mathcal{C}^P_{2,1}}{2\,\mathcal{C}^P_{2,0}}-\frac{1}{2}\left(\frac{\overline{m}_c}{M_c}\right)^{2}
\right.\nonumber\\
&\qquad\left.
\times\left[
\frac{a^{P,1}_{2}\mathcal{C}^P_{1,0}+a^{P,0}_{2}\mathcal{C}^P_{1,1}}{\mathcal{C}^P_{2,0}}
-\frac{3\,a^{P,0}_{2}\mathcal{C}^P_{1,0}\mathcal{C}^P_{2,1}}
{2\left(\mathcal{C}^P_{2,0}\right)^{2}}
\right]\right\},
\end{align}
which are numerically $b^{P,0}_{1}=58.1179$ and $b^{P,1}_{1}=168.089+230.676\,(\overline{m}_c/M_c)^{2}$.
Although the relation between the charm-quark pole mass $M_c$ and the running mass $\overline{m}_c$ is known through four loops~\cite{Marquard:2015qpa,Marquard:2016dcn}, the one-loop expression~\cite{Tarrach:1980up} is sufficient for the nonperturbative contribution at NLO:
\begin{equation}
M_c=\overline{m}_c(\mu_r)\left[1+\left(\frac{4}{3}+\ln\frac{\mu_r^{2}}{\overline{m}_c^{2}(\mu_r)}\right)a_s(\mu_r)\right].
\end{equation}

In our numerical calculations we adopt the running charm-quark mass $\overline{m}_c(\overline{m}_c)=1272.9\pm4.5~\mathrm{MeV}$~\cite{PDG:2026mpi}. The coefficient functions $\mathcal{C}^{P}_{n,i}$ of Eq.~(\ref{eq1}) are used in their four-flavor form, $n_f=4$ being the number of active flavors appropriate to the scale $\mu_r\sim\overline{m}_c$ at which the series is written, whereas the coupling is instead evaluated with the $n_f$ appropriate to its own scale. The charm-quark mass at any other scale is evolved by means of Eq.~(\ref{RGE2}), and the strong coupling constant is obtained by solving the RGE, Eq.~(\ref{RGE1}), at four loops~\cite{Chetyrkin:1997sg}, the evolution being determined by $\Lambda^{(n_f)}_{\mathrm{QCD}}$ with flavor matching imposed at the charm and bottom thresholds. For the PMC scales of $\mathcal{R}^{P}_{1}$, which lie below $\overline{m}_c$, this means that $\alpha_s(Q_*)$ is the three-flavor coupling, related to $\alpha_s(M_Z)$ by matching at the charm mass.
\begin{table*}[htb]
\centering
\begin{tabular}{l c c c c c c}
\toprule
Observable & \cite{Maezawa:2016vgv} & \cite{Petreczky:2019ozv} & \cite{HPQCD:2008kxl} & \cite{McNeile:2010ji} & \cite{Petreczky:2020tky} & \cite{Nakayama:2016atf} \\
\midrule
$M^{P,\mathrm{lat}}_{0}$ & - & $1.705\pm0.005$ & $1.708\pm0.007$ & $1.708\pm0.005$ & $1.7037\pm0.0027$ & $1.699\pm0.008$\\
$\mathcal{R}^{P,\mathrm{lat}}_{1}$ & $1.188\pm0.004$ & $1.1886\pm0.0013$ & $1.197\pm0.004$ & - & $1.1881\pm0.0007$ & $1.199\pm0.004$ \\
\bottomrule
\end{tabular}
\caption{Lattice results for the moment $M^{P,\mathrm{lat}}_{0}$ and the ratio $\mathcal{R}^{P,\mathrm{lat}}_{1}$ of the charm-quark pseudoscalar current correlators. The values are converted to the normalization of Eq.~(\ref{eq1}); they are the inputs of the extraction summarized in Table~\ref{asmzp2}.}
\label{expMnPc}
\end{table*}
\begin{table*}[htb]
\centering
\renewcommand{\arraystretch}{1.45}
\begin{tabular}{c c c c c c c c c c}
\toprule
 & & \multicolumn{3}{c}{Determined parameters} & \multicolumn{5}{c}{Uncertainties in $\alpha_s(M_Z)$ ($\times 10^{-5}$)} \\
\cmidrule(lr){3-5}\cmidrule(lr){6-10}
Moments & Ref. & $\alpha_s(M_Z)$ & $Q_*$ (GeV) & $\Lambda_{\mathrm{QCD}}^{(n_f=5)}$ (MeV) & $\Delta m_c$ & $\Delta\mathrm{n.p.}$ & $\Delta_{\mathrm{lat}}$ & $\Delta_{\mathrm{input}}$ & $\Delta_{\mathrm{PAA}}$ \\
\midrule
$M^{P}_{0}$ &\cite{Petreczky:2019ozv} & 0.1159 & 1.4825 & 185.1 & $\pm 7.8$ & $^{+10.3}_{-10.4}$ & $^{+39.1}_{-40.1}$ & $^{+41.2}_{-42.2}$ & $^{+573.8}_{-238.6}$ \\
 &\cite{HPQCD:2008kxl} & 0.1162 & 1.4785 & 187.7 & $^{+7.8}_{-7.9}$ & $^{+10.1}_{-10.2}$ & $^{+53.7}_{-55.6}$ & $^{+55.2}_{-57.1}$ & $^{+564.8}_{-241.9}$ \\
 &\cite{McNeile:2010ji} & 0.1162 & 1.4785 & 187.7 & $^{+7.8}_{-7.9}$ & $^{+10.1}_{-10.2}$ & $^{+38.5}_{-39.5}$ & $^{+40.6}_{-41.6}$ & $^{+564.8}_{-241.9}$ \\
 &\cite{Petreczky:2020tky} & 0.1158 & 1.4842 & 184.0 & $\pm 7.8$ & $^{+10.4}_{-10.5}$ & $^{+21.4}_{-21.7}$ & $^{+25.0}_{-25.3}$ & $^{+577.7}_{-237.1}$ \\
 &\cite{Nakayama:2016atf} & 0.1154 & 1.4904 & 180.0 & $^{+7.7}_{-7.8}$ & $\pm 10.7$ & $^{+64.0}_{-66.7}$ & $^{+65.3}_{-68.0}$ & $^{+593.0}_{-231.9}$ \\
\midrule
$\mathcal{R}^{P}_{1}$ &\cite{Maezawa:2016vgv} & 0.1163 & 1.1463 & 189.3 & $\pm 8.0$ & $^{+16.9}_{-17.0}$ & $^{+71.5}_{-70.5}$ & $^{+73.9}_{-73.0}$ & $^{+370.1}_{-364.8}$ \\
 &\cite{Petreczky:2019ozv} & 0.1164 & 1.1454 & 190.5 & $\pm 8.0$ & $^{+16.9}_{-17.0}$ & $^{+23.1}_{-23.0}$ & $\pm29.7$ & $^{+364.4}_{-368.5}$ \\
 &\cite{HPQCD:2008kxl} & 0.1180 & 1.1314 & 207.9 & $^{+8.2}_{-8.3}$ & $^{+17.8}_{-17.7}$ & $^{+80.6}_{-74.7}$ & $^{+83.0}_{-77.2}$ & $^{+193.9}_{-429.0}$ \\
 &\cite{Petreczky:2020tky} & 0.1163 & 1.1462 & 189.5 & $\pm 8.0$ & $^{+16.9}_{-17.0}$ & $\pm 12.4$ & $^{+22.4}_{-22.5}$ & $^{+369.1}_{-365.4}$ \\
 &\cite{Nakayama:2016atf} & 0.1183 & 1.1275 & 212.5 & $\pm 8.3$ & $^{+18.5}_{-18.3}$ & $^{+86.1}_{-77.1}$ & $^{+88.5}_{-79.7}$ & $^{+171.1}_{-447.2}$ \\
\bottomrule
\end{tabular}
\caption{The PMC scales $Q_*$ and the extracted values of the strong coupling constant $\alpha_s(M_Z)$ at the $Z$-boson mass scale, obtained from the zeroth moment and the first moment ratio of the charm-quark pseudoscalar current correlators within the PMC approach; $Q_*$ denotes $Q^{P,n}_{*}$ for the corresponding moment. The uncertainties are the input-parameter uncertainty $\Delta\overline{m}_c(\overline{m}_c)=\pm4.5~\mathrm{MeV}$ (``$\Delta m_c$''), the nonperturbative uncertainty (``$\Delta\mathrm{n.p.}$'') induced by the uncertainty $\Delta\langle\mathcal{G}_2\rangle=\pm0.004~\mathrm{GeV}^4$ of the input gluon condensate of Eq.~(\ref{npM0}), the lattice uncertainty (``$\Delta_{\mathrm{lat}}$'') propagated from the errors of Table~\ref{expMnPc}, and the Pad\'e approximation (PAA) estimate of the uncalculated $\mathrm{N^{4}LO}$ term (``$\Delta_{\mathrm{PAA}}$''); the column ``$\Delta_{\mathrm{input}}$'' combines the lattice, condensate, and mass uncertainties in quadrature for a single lattice input and does not include the PAA estimate, which is quoted separately in the text. The value of $\Lambda^{(n_f=5)}_{\mathrm{QCD}}$ is a derived parameter of the four-loop evolution, quoted for convenience.}
\label{asmzp2}
\end{table*}
Using the perturbative coefficients for the moments $M^{P}_{n}$ of the charm-quark pseudoscalar current correlators from Refs.~\cite{Maier:2009fz,Maier:2017ypu}, we obtain the following PMC series
\begin{align}
M^{P,\mathrm{pert}}_{0} &= 1.3333 + 3.1111\,a_s(Q^{P,0}_{*}) + 7.8313\,a_s^{2}(Q^{P,0}_{*}) \nonumber\\
&\quad - 46.4147\,a_s^{3}(Q^{P,0}_{*}), \\
\mathcal{R}_{1}^{P,\mathrm{pert}} &= 0.9661 + 1.8186\,a_s(Q^{P,1}_{*}) + 3.1465\,a_s^{2}(Q^{P,1}_{*}) \nonumber\\
&\quad - 32.4570\,a_s^{3}(Q^{P,1}_{*}).
\end{align}
The effective scales $Q_{*}^{P,n}$ (denoted generically by $Q_*$ below) are obtained by solving Eq.~(\ref{Qstar}) iteratively. The running coupling is evolved at the four-loop level in the $\overline{\mathrm{MS}}$ scheme, with the flavor matching described above, so that the intermediate quantity $\Lambda^{(n_f)}_{\mathrm{QCD}}$ stands in one-to-one correspondence with $\alpha_s(M_Z)$ at $M_Z=91.1876~\mathrm{GeV}$~\cite{PDG:2026mpi}.

After incorporating the nonperturbative corrections of Eqs.~(\ref{npM0}) and~(\ref{npR1}), we compare the resulting predictions with the lattice results for these moments and extract the corresponding values of $\alpha_s$ by requiring the theory to reproduce the lattice data. Lattice QCD provides reliable nonperturbative determinations of these moments, in particular of the zeroth moment $M^{P}_{0}$ and of the ratio $\mathcal{R}^{P}_{1}$~\cite{HPQCD:2008kxl, McNeile:2010ji, Nakayama:2016atf, Maezawa:2016vgv, Petreczky:2019ozv, Petreczky:2020tky}. Only a limited number of independent lattice inputs is available; the main results are collected in Table~\ref{expMnPc}. The extracted values of $Q_*$, $\Lambda^{(n_f=5)}_{\mathrm{QCD}}$, and $\alpha_s(M_Z)$ are summarized in Table~\ref{asmzp2}. 

The results of Refs.~\cite{Petreczky:2019ozv} and~\cite{Petreczky:2020tky} are obtained on the same gauge-field configurations, the latter analysis extending the former one and improving on its statistics. We therefore list both sets in Tables~\ref{expMnPc} and~\ref{asmzp2}, but in the numerical analysis described below we retain only the newer one~\cite{Petreczky:2020tky}, which supersedes the earlier analysis. The same holds for Refs.~\cite{HPQCD:2008kxl} and~\cite{McNeile:2010ji}, two successive analyses of the same MILC configurations by the same collaboration. Both appear in the tables, but only \cite{McNeile:2010ji} enters the average of $M^{P}_{0}$; for $\mathcal{R}^{P}_{1}$ no value is quoted in Ref.~\cite{McNeile:2010ji}, so the entry of Ref.~\cite{HPQCD:2008kxl} is retained.

Two of the four entries for $\mathcal{R}^{P}_{1}$ in Table~\ref{asmzp2}, namely HPQCD with $\alpha_s(M_Z)=0.1180$ and Nakayama with $0.1183$, give noticeably higher values than the $0.1163$ obtained from the Maezawa and Petreczky sets, and this is the origin of the large $\chi^2/\mathrm{dof}$ obtained below. Both entries are of comparable weight, since each carries a lattice error of $\pm0.004$ on the ratio and their propagated input uncertainties, $0.00080$ and $0.00084$, differ only marginally; neither can therefore be dismissed as a low-weight outlier, and we do not attempt to trace the origin of the difference. It may lie in the lattice normalization or in the continuum extrapolation of the individual analyses, or in the perturbative input used in comparing theory with the lattice moments, and it cannot be disentangled from the published results alone. We retain both entries in the average, following the PDG prescription, and account for the dispersion through the PDG scale factor $S$, which is defined and evaluated below; this ensures that the combined error reflects the observed spread rather than the statistical precision of a single input. We note, however, that the scale factor absorbs the tension without resolving it, and that a fuller treatment would require a correlation matrix incorporating the common systematics (scale setting, continuum extrapolation) that are not included in the individual errors; lacking such information, the scale-factor procedure is the appropriate conservative choice.

To illustrate the structure of the extraction, we take the entries of Ref.~\cite{Petreczky:2019ozv} in Table~\ref{asmzp2} as a concrete example; we obtain the PMC scales $Q^{P,0}_{*}\simeq1.4825~\mathrm{GeV}$ for the moment $M^{P}_{0}$ and $Q^{P,1}_{*}\simeq1.1454~\mathrm{GeV}$ for the ratio $\mathcal{R}^{P}_{1}$, with the corresponding couplings $a_s(Q^{P,0}_{*})\simeq0.1084$ ($\alpha_s\simeq0.3404$) and $a_s(Q^{P,1}_{*})\simeq0.1331$ ($\alpha_s\simeq0.4183$). The perturbative and nonperturbative contributions read
\begin{align}
M^{P,\mathrm{pert}}_{0}&=1.3333+0.3371+0.0920-0.0590,\label{pmcN}\\
M^{P,\mathrm{n.p.}}_{0}&=0.0016,\\
\mathcal{R}_{1}^{P,\mathrm{pert}}&=0.9661+0.2421+0.0558-0.0766,\\
\mathcal{R}_{1}^{P,\mathrm{n.p.}}&=0.0012,
\end{align}
where the four terms in the perturbative series correspond to the LO, NLO, NNLO, and N$^3$LO contributions, respectively. The nonperturbative corrections amount to $0.09\%$ of $M^{P}_{0}$ and $0.10\%$ of $\mathcal{R}^{P}_{1}$, i.e., the extraction is driven by the perturbative input and the condensate enters only at the level of the quoted uncertainties. The two series behave rather differently: the ratios $|\mathrm{N}^i\mathrm{LO}|/\mathrm{LO}$ are $1:0.253:0.069:0.044$ for $M^{P}_{0}$, but $1:0.251:0.058:0.079$ for $\mathcal{R}^{P}_{1}$. For the ratio the N$^3$LO term is larger in magnitude than the NNLO one, so that the series is at the edge of its applicability and an estimate of the unknown higher-order contributions is mandatory. That the last term grows is not a renormalon effect---the PMC has already absorbed the factorially growing, scale-dependent terms into the running coupling and the running mass---but a property of the conformal series itself: with the logarithms resummed, the coefficients $r_{i,0}$ carry no scale dependence, and at $Q_*\simeq1.1~\mathrm{GeV}$ the suppression by $a_s(Q_*)$ is too weak to offset their growth. The convergence criterion of Ref.~\cite{Dehnadi:2015fra}, which requires each term to be smaller than the preceding one, is therefore not satisfied by the series for $\mathcal{R}^{P}_{1}$, and we estimate its truncation conservatively, as described below.

The origin of this behavior is the location of the PMC scale. For the ratio, the scale $Q^{P,1}_{*}\in[1.1275,1.1463]~\mathrm{GeV}$ (Table~\ref{asmzp2}) lies below the charm-quark mass; that is, it is set by the gap between the low-$q^2$ region probed by $\mathcal{R}^{P}_{1}$ and the charm threshold, rather than by $\overline{m}_c$ itself. Since $a_s(Q_*)\simeq0.13$ ($\alpha_s\simeq0.41$) at this scale, the coupling is sizable, so the truncation of the series, rather than the lattice precision, dominates the theoretical uncertainty. The PMC scale represents the typical momentum transfer of the process and is the scale at which the resummed logarithms $\ln(Q_*^{2}/\overline{m}_c^{2})$ are absorbed into the coupling; that it lies below $\overline{m}_c$ simply reflects that these logarithms are large and negative. For $M^{P}_{0}$ the situation is milder: $Q^{P,0}_{*}\simeq1.48~\mathrm{GeV}$ and $a_s\simeq0.11$, so the series is better behaved and its parametric uncertainty is smaller than that of the ratio, even though the lattice inputs entering it are the coarser ones.

To estimate the unknown higher-order contribution, we adopt the Pad\'e approximation (PAA)~\cite{Basdevant:1972fe}, which approximates the series by a rational function, i.e., a ratio of polynomials, and thereby estimates the unknown coefficients. In Ref.~\cite{Yu:2026sso}, the $[0/2]$-type Pad\'e approximant is preferred for the charm-quark pseudoscalar current correlator.\footnote{In Ref.~\cite{Du:2018dma}, the PAA was applied to the renormalon-free PMC series. The PMC+PAA combination was tested on three observables known through four loops, namely $R_{e^+e^-}$, $R_\tau$, and $\Gamma(H\to b\bar b)$. For all three, the Pad\'e-reconstructed higher-order conformal coefficients agree with the exact values at the percent level, with the agreement improving as more known orders are included, and the all-orders estimates satisfy the scheme-independent generalized Crewther relations. The $[0/2]$ form is further favored because it reproduces all three known coefficients and, as shown in Ref.~\cite{Maier:2017ypu}, describes the known higher orders of the vacuum-polarization correlators accurately.} This choice yields the following prediction for the uncalculated coefficient $r_{4,0}$:
\begin{equation}
r^{\mathrm{PAA}}_{4,0}= \frac{{r}_{2,0}\left(2{r}_{1,0}{r}_{3,0}-{r}^{2}_{2,0}\right)}{{r}^{2}_{1,0}}.
\label{PAA02}
\end{equation}
Although the PAA estimate is not a direct QCD calculation, it incorporates all known coefficients and thus gives a far sharper and better-constrained handle on the first uncalculated term than a crude order-of-magnitude argument, while remaining a diagnostic of the possible size of higher-order effects.

The uncertainty from the uncalculated higher-order terms is estimated as $\Delta_{\mathrm{PAA}}=\pm |r^{\mathrm{PAA}}_{4,0}|a_s^{4}(Q_*)$, which gives $\pm283.294\,a_s^{4}(Q_*)$ for $M^{P}_{0}$ and $\pm121.734\,a_s^{4}(Q_*)$ for $\mathcal{R}^{P}_{1}$.\footnote{The aim of this comparison is to benchmark the PAA against a cruder rule of thumb that extrapolates only the magnitudes of the two last known coefficients, $|r_{4,0}|=|r_{3,0}|^{2}/|r_{2,0}|$; it gives $275$ and $335$ for $M^{P}_{0}$ and $\mathcal{R}^{P}_{1}$, to be compared with $283$ and $122$. The PAA uses the full known series rather than a rough magnitude scaling, and is correspondingly better constrained: adopting the cruder rule would enlarge the truncation error of $\mathcal{R}^{P}_{1}$ by a factor of about three.} In terms of the coupling these displacements amount to a few times $10^{-3}$ in $\alpha_s(M_Z)$, as listed in Table~\ref{asmzp2}. The estimate is deliberately conservative: it assigns to the truncation the full size of the first uncalculated term, without assuming that the following orders are further suppressed. Even so, the last known term is only $4.4\%$ of the leading one for the moment and $7.9\%$ for the ratio, and the estimated truncation is smaller still, while the displacements exceed the parametric uncertainties of Table~\ref{asmzp2} by an order of magnitude: the uncalculated higher orders, not the precision of the data, dominate the uncertainty of the extraction.

The uncertainty $\Delta_{\mathrm{PAA}}$ alone would allow values of $\alpha_s$ that lie far outside the region where the perturbative expansion is under control. We therefore keep only those values of $r_{4,0}$ for which the moment and $Q_*$ equations admit a solution with $Q_*\gtrsim1~\mathrm{GeV}$, well above $\Lambda_{\mathrm{QCD}}$, and $a_s(Q_*)<0.2$. The admissible range is further bounded by the requirement that the resulting theoretical moment still reproduce the lattice input $M^{P,\mathrm{lat}}_{n}$. For each lattice input we repeat the extraction. Since $r_{4,0}$ in Eq.~(\ref{PAA02}) is built from the conformal coefficients evaluated at the input's own $Q_*$ and $a_s(Q_*)$, the resulting shift is specific to each entry; it is listed in the column $\Delta_{\mathrm{PAA}}$ of Table~\ref{asmzp2}. As an estimate of an uncalculated order rather than an uncertainty of a measured quantity, this shift is quoted separately rather than merged into $\Delta_{\mathrm{input}}$.

We combine the nonredundant measurements for each observable in Table~\ref{asmzp2}, following the Particle Data Group's method~\cite{PDG:2026mpi}; as explained above, only the newer analysis of each of the two pairs of correlated inputs~\cite{Petreczky:2020tky,McNeile:2010ji} is retained, so that three entries enter the average of $M^{P}_{0}$ and four that of $\mathcal{R}^{P}_{1}$. Each entry is weighted by the inverse square of its input uncertainty, $w_i=1/\sigma_i^{2}$, where $\sigma_i$ is the symmetrized value of the column $\Delta_{\mathrm{input}}$ in row $i$, i.e., $\sigma_i=(\sigma_i^{+}+\sigma_i^{-})/2$, the mean of its upper and lower errors; the combined value and its uncertainty are
\begin{equation}
\bar{\alpha}_s=\frac{\sum_i w_i\,\alpha_{s,i}}{\sum_i w_i},\qquad
\sigma_{\bar{\alpha}_s}=\Big(\sum_i w_i\Big)^{-1/2}.
\end{equation}
The consistency of the inputs is tested through
\begin{equation}
\chi^2=\sum_i w_i\big(\alpha_{s,i}-\bar{\alpha}_s\big)^2,
\end{equation}
and, whenever $\chi^2/(N-1)>1$, where $N$ is the number of entries combined ($N=3$ for $M^{P}_{0}$, $N=4$ for $\mathcal{R}^{P}_{1}$), the uncertainty is multiplied by the scale factor $S=\sqrt{\chi^2/(N-1)}$; otherwise $S=1$. For the zeroth moment we find $\chi^2/\mathrm{dof}=0.6$, so that $S=1$ and
\begin{equation}
\alpha_s(M_Z)\big|^{M^{P}_{0}}_{\mathrm{PMC}} = 0.1159 \pm 0.0002,
\end{equation}
while for the ratio we find $\chi^2/\mathrm{dof}=3.0$, i.e., $S=1.7$, and
\begin{equation}
\alpha_s(M_Z)\big|^{\mathcal{R}_{1}^{P}}_{\mathrm{PMC}} = 0.1165\pm0.0003.
\end{equation}
These parametric uncertainties, $0.2\%$ and $0.3\%$, reflect only the statistical combination of the individual lattice errors; possible correlations among the remaining lattice inputs, such as common scale-setting and continuum-extrapolation systematics, are not included.

As mentioned above, the truncation of the series is the dominant source of theoretical uncertainty. Since the Pad\'e shift is not a statistical uncertainty, we do not average it over the entries but instead take its extremal values, quoting the largest displacement in each direction. Our final results therefore read
\begin{align}
\alpha_s(M_Z)\big|^{M^{P}_{0}}_{\mathrm{PMC}} &= 0.1159 \pm 0.0002^{+0.0059}_{-0.0024},  \label{final-M} \\
\alpha_s(M_Z)\big|^{\mathcal{R}^{P}_{1}}_{\mathrm{PMC}} &= 0.1165 \pm 0.0003^{+0.0037}_{-0.0045}.  \label{final-R}
\end{align}
Here the first, symmetric error combines the lattice, condensate, and charm-mass uncertainties of the entries entering the average, as described above, while the second, asymmetric error is the truncation uncertainty estimated from the PAA of Eq.~(\ref{PAA02}). The truncation error is quoted separately rather than merged into $\Delta_{\mathrm{input}}$, which keeps the parametric precision of the extraction explicit.

We quote the deviations from the reference determinations in units of the combined standard deviation $\sigma$, obtained by combining in quadrature the uncertainty of our result and that of the reference; the truncation uncertainty of our result enters at its symmetrized value $(\sigma^{+}+\sigma^{-})/2$ defined above. Using instead the root-mean-square of the two truncation errors changes the deviations quoted below by less than $0.04\sigma$. Including the truncation uncertainty is essential if the comparison is to be informative: the parametric uncertainties obtained above, $0.0002$ and $0.0003$, are much smaller than the truncation uncertainty, which is common to the two extractions, so that a comparison based on the parametric errors alone would be dominated by a common shift and would be uninformative. Relative to the PDG world average $\alpha_s(M_Z)=0.1180\pm0.0009$~\cite{PDG:2026mpi}, the deviations are $0.49\sigma$ for $M^{P}_{0}$ and $0.36\sigma$ for $\mathcal{R}^{P}_{1}$; relative to the unweighted $e^{+}e^{-}$ average $\alpha^{e^{+}e^{-}}_s(M_Z)=0.1189\pm0.0037$~\cite{PDG:2026mpi}, they are $0.54\sigma$ and $0.43\sigma$, respectively. Both determinations therefore agree with either reference to within $1\sigma$. The smaller deviation for $\mathcal{R}^{P}_{1}$ reflects the fact that it is better determined, since the mass dependence and part of the individual moment uncertainties cancel in the ratio.

\begin{figure}[htb]
\centering
\includegraphics[width=0.48\textwidth]{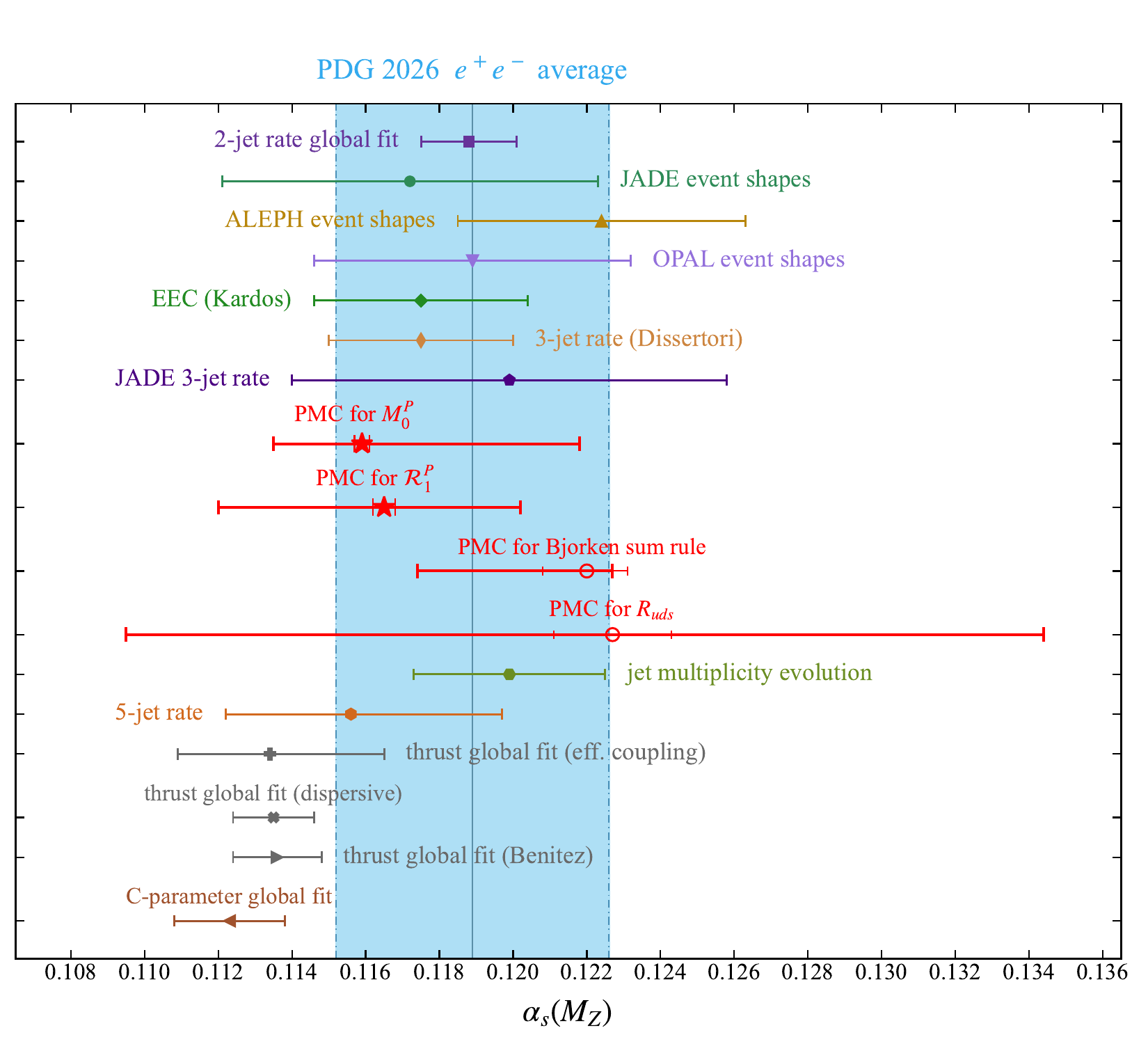}
\caption{Comparison of the $\alpha_s(M_Z)$ values determined with the PMC method---from the moments of the charm-quark pseudoscalar current correlators, from the $R_{uds}$ measurements~\cite{Shen:2023qgz}, and from the Bjorken sum rule~\cite{Yu:2025klo}---with selected determinations from $e^{+}e^{-}$ annihilation. The four PMC values are shown as red error bars; for the two obtained in this work, the bars include both the parametric and the truncation uncertainties quoted in Eqs.~(\ref{final-M}) and~(\ref{final-R}), while those of the other two are taken from the original analyses. The sky-blue band indicates the unweighted $e^{+}e^{-}$ average $\alpha^{e^{+}e^{-}}_s(M_Z)=0.1189\pm0.0037$~\cite{PDG:2026mpi}. Its contributing determinations are the LEP+PETRA 2-jet rate global fit (purple)~\cite{Verbytskyi:2019zhh}, the JADE event shapes (green)~\cite{Bethke:2009ehn}, the ALEPH event shapes (gold)~\cite{Dissertori:2009ik}, the OPAL event shapes (violet)~\cite{OPAL:2011aa}, the energy-energy correlation global fit (dark green)~\cite{Kardos:2018kqj}, the Dissertori 3-jet rate (light chestnut)~\cite{Dissertori:2009qa}, and the JADE 3-jet rate (dark blue)~\cite{Schieck:2012mp}. The four classes of determinations in the lower group are the scale evolution of quark and gluon jet multiplicities (light green)~\cite{Bolzoni:2013rsa}, the NLO 5-jet rate at LEP (orange)~\cite{Frederix:2010ne}, the thrust global fit in three variants (gray)~\cite{Gehrmann:2012sc,Abbate:2010xh,Benitez:2024nav}, and the $C$-parameter global fit (brown)~\cite{Hoang:2015hka}.}
\label{as}
\end{figure}

A comparison of our determination of $\alpha_s(M_Z)$ with other determinations is shown in Fig.~\ref{as}. The uncertainty of the present determination, dominated by the truncation of the perturbative series, is several times larger than that of the lattice determinations of $\alpha_s(M_Z)$, for which the FLAG average, $\alpha_s(M_Z)=0.1184(8)$~\cite{FLAG:2022}, has a sub-percent uncertainty. The FLAG average rests on several classes of lattice determinations, among them the static-quark potential, Wilson loops, and two-point functions of heavy-quark currents. Our results, Eqs.~(\ref{final-M}) and~(\ref{final-R}), deviate from this average by $0.59\sigma$ and $0.45\sigma$, so the OPE description with PMC scale setting agrees with the lattice determinations of the coupling in the charm region. The PMC approach has also been applied to determinations of $\alpha_s(M_Z)$ from other processes, such as the $R_{uds}$ measurements~\cite{Shen:2023qgz} and the Bjorken sum rule~\cite{Yu:2025klo}; all of them agree with the $e^{+}e^{-}$ average to within $1\sigma$, and our determination rests on a different class of observables.

In this paper, unlike in Ref.~\cite{Yu:2026sso}, where $\alpha_s(M_Z)$ is an input and the moments yield the quark masses, we have determined $\alpha_s(M_Z)$ from the zeroth moment $M^{P}_{0}$ and the ratio $\mathcal{R}^{P}_{1}$ of the charm-quark pseudoscalar correlator, with PMC scale setting. Both depend on $\overline{m}_c$ only logarithmically and receive power corrections at the $10^{-3}$ level, so the extraction is well under control. Matching to the lattice inputs of Table~\ref{expMnPc} gives, for the parametric uncertainties alone, $\alpha_s(M_Z)\big|^{M^{P}_{0}}_{\mathrm{PMC}}=0.1159\pm0.0002$ and $\alpha_s(M_Z)\big|^{\mathcal{R}^{P}_{1}}_{\mathrm{PMC}}=0.1165\pm0.0003$, the errors collecting the lattice, condensate, and mass uncertainties. Applying the PMC removes the renormalon-induced divergence and the scale dependence of the series. However, the suppression by powers of $\alpha_s$ does not offset the increase of the conformal coefficients, and the truncation still dominates the error budget; estimated with the Pad\'e approximation, the first uncalculated order shifts these values by $^{+0.0059}_{-0.0024}$ and $^{+0.0037}_{-0.0045}$, and the final results are those of Eqs.~(\ref{final-M}) and~(\ref{final-R}). These two intervals are consistent with the PDG world average quoted above and with the other determinations collected in Fig.~\ref{as}. Looking ahead, the $\mathcal{O}(\alpha_s^4)$ coefficients of the moments, together with lattice moments featuring a controlled continuum extrapolation and $\overline{\mathrm{MS}}$ conversion, would substantially reduce this truncation error and might make a determination of accuracy comparable to the world average feasible.

\medskip

\textbf{Acknowledgments.} This work was supported in part by the National Natural Science Foundation of China under Grants No.~12305091, No.~12575080, and No.~12547101, by the Sichuan Science and Technology Program (No.~2024NSFSC1367 and No.~2026NSFSC0758), by the Research Fund for the Doctoral Program of the Southwest University of Science and Technology under Contracts No.~23zx7122 and No.~24zx7117, and by the Fundamental Research Funds for the Central Universities Grant No.~2026CDJZKPT-10.

\end{document}